\documentclass[smallextended]{svjour3}
\usepackage{comment}
\usepackage[svgnames]{xcolor}
\usepackage{soul}
\usepackage[inline]{enumitem}
\usepackage{xspace}
\usepackage{tabularx}
\usepackage{booktabs}
\usepackage{amsmath}
\usepackage{z-eves}
\usepackage{fancyvrb}
\usepackage{graphicx}
\usepackage[subrefformat=parens]{subcaption}
\usepackage[colorlinks,linkcolor=blue,citecolor=blue,urlcolor=blue]{hyperref}
\usepackage{pgfplots}
\usepgfplotslibrary{statistics}

\newcommand{\qual}{\mathcal{Q}}
\newcommand{\quale}{\emph{Quality}\xspace}
\newcommand{\effe}{\emph{Effort}\xspace}
\newcommand{\eff}{\mathcal{E}}
\newcommand{\cyc}{\bar S}
\newcommand{\cog}{\bar C}
\newcommand{\modu}{\bar M}
\newcommand{\corr}{\mathcal{C}}
\newcommand{\corre}{\emph{Correctness}\xspace}
\newcommand{\card}[1]{\vert #1 \vert}

\newcommand{\tac}{\hspace*{2em}}

\newif\ifcomments
\commentstrue 

\title{A Controlled Experiment on the Effects of Formal Specifications in Software Quality}

\author{Maximiliano Cristi\'a \and Alfredo Capozucca \and Federico Stizza }

\institute{
Maximiliano Cristi\'a \at Universidad Nacional de Rosario and CIFASIS, Argentina
\\\email{cristia@cifasis-conicet.gov.ar}
\and
Alfredo Capozucca \at University of Luxembourg, Luxembourg \\
\email{alfredo.capozucca@uni.lu}
\and
Federico Stizza \at Universidad Nacional de Rosario, Argentina \\
\email{federico.stizza@gmail.com}}

\titlerunning{A Controlled Experiment on Formal Specifications}
\authorrunning{M. Cristi\'a, F. Stizza, A. Capozucca}

\begin{document}

\maketitle

\begin{abstract}
We report on the results of an experiment involving software developers concerning the effects of formal specifications in software quality.
The formal methods (FM) community has advocated for years that the inclusion of formal specifications in the software development process produces better software without incurring in significant delays---particularly when it comes to critical software.
There exists a large number of industrial projects and case studies where FM deliver high quality software.
Nevertheless, there is only a handful of reports on controlled experiments where the inclusion of FM is tested against the lack of them.
Hence, we have conducted a controlled experiment involving 28 software developers divided into two groups who were required to implement the same program.
The experimental group is given a formal specification whereas the Control group receives informal requirements.
The statistical outcome of the experiment is null: the average quality of the  programs delivered by both groups is statistically indistinguishable.
However, when other development activities (e.g. testing) are considered the inclusion of FM would definitely yield better software.
\end{abstract}

\keywords{formal methods; controlled experiment; software requirements; software development process}

\section{Introduction}
Formal methods (FM) have been proposed as a means to produce higher quality software, even critical, correct-by-construction, bug-free software, since more than 40 years ago.
There are a number of success stories supporting that proposal \cite{DBLP:journals/software/Hall96,%
DBLP:conf/fmics/GaravelBP20,%
DBLP:journals/fac/BeekCCGGHKLLR0S25,%
DBLP:journals/cacm/BrookerD25,%
DBLP:journals/tocs/KleinAEMSKH14}.
On the other hand, the vast number of failed projects and poor quality software plagued with bugs \cite{DBLP:journals/computer/Wolf16,%
charette2025trillion,%
Goldstein,%
Charette,%
Risks} where FM were \emph{not} applied can be used as another argument in favor of FM.

However, from a scientific point of view, the fact that a project where FM are applied yields better software whereas \emph{another} project where FM are \emph{not} applied yields worse software, is not a conclusive evidence about their capacity to produce better software.
The reason for that is that the use or not use of FM might not be the only variable that distinguishes one project from the other.
For instance, differences in the background and experience of the teams involved in both projects, differences in the complexity of the projects, differences in the development technologies used in both projects, and differences in the application domain of each project, to name just a few, could affect the resulting quality.

In an attempt to provide more conclusive evidence on the capacity of FM to produce better software, we have carried out a controlled experiment involving 28 software developers where, to the best of our knowledge, we have eliminated all the confounding variables thus making the use or not use of a formal specification the only independent variable when it comes to implement a program from a formal specification.
The 28 developers are divided into two groups asked to implement the same program: the experimental group receives only a formal specification while the Control group receives only informal requirements.
Then, we measure the effort required to implement these programs and some aspects of their quality (including correctness) using a combination of classic quality metrics, such as cyclomatic and cognitive complexity, and by running 35 functional test cases formally derived from the specification.

\subsection{\label{hyp}Research Questions and Hypotheses}
The research questions (RQ) addressed in this work are the following:
\begin{enumerate}[label=\textsf{RQ\arabic*},leftmargin=1cm]
\item Does implementing a program only from formal specifications produce a higher quality program than when implemented only from informal requirements?
\item Does implementing a program only from formal specifications produce a more correct program than when implemented only from informal requirements?
\item Does implementing a program only from formal specifications require more effort than when implemented only from informal requirements?
\end{enumerate}

Before establishing the experimental hypotheses we provide definitions for quality and correctness as used in this work (specific details in Section \ref{experiment}).
\begin{itemize}
\item Quality (of the source code).
This work restricts quality to the source code of a program and is defined as a metric that results from the combination of three independent metrics: cyclomatic complexity, cognitive complexity and modularity.
\item Correctness.
We say that a program implementing a given specification is more correct than another program implementing the same specification if the former passes more test cases, of a given test set, than the latter
\end{itemize}

Therefore, departing from the above questions and definitions, this work tests the following hypotheses.
\begin{enumerate}[label=\textsf{H\arabic*}]
\item The average quality of programs developed only from formal specifications is higher than that of programs developed only from informal requirements.
\item The average correctness of programs developed only from formal specifications is higher than that of programs developed only from informal requirements.
\item There is no significant difference in the required effort to implement programs only from formal specifications compared to implementing them only from informal requirements.
\end{enumerate}

\subsection{Related Work}
Although there is vast literature on empirical Software Engineering, the empirical assessment of FM is less common.
Looking at works empirically measuring the effects of formal specifications on the quality and correctness of implementations we have found the following.
Goel and Sahoo \cite{DBLP:conf/issre/GoelS91} give a Z formal specification \cite{Potter} of an anti-missile system to 2 programmers who develop C programs while at the same time informal requirements of the same system are given to other 3 programmers who develop Ada programs.
According to the authors, the use of formal specifications provides more reliable implementations in terms of the number of errors detected.
The low number of participants involved in this experiment makes these results less significant from a statistical point of view.
Sobel and Clarkson \cite{DBLP:journals/tse/SobelC02} conduct an experiment with students consisting of developing an elevator system.
The experimental group (6 teams of 2-3 students) had to develop a formal specification of the system and then an implementation, whereas the Control group (13 teams) just implemented the system.
The solutions are compared in terms of correctness, conciseness, and complexity.
The conclusion is that the experimental group's solutions are found to be far more correct than the Control group's solutions.
However, Berry and  Tichy \cite{DBLP:journals/tse/BerryT03} identify several methodological flaws in Sobel's experiment making their conclusions less reliable.

We believe our experiment improves over Goel's and Sobel's as it involves 30 developers and follows a set of good experimental practices.  
In fact, whenever possible, we have followed the guidelines set forth by ter Beek and Ferrari \cite{DBLP:journals/mdpisoftware/BeekF22} for empirical studies involving FM, as well as the ACM SIGSOFT standard for Software Engineering research \cite{DBLP:journals/corr/abs-2010-03525}.
See more details in Section \ref{experiment}.

Our study aims at measuring the differences between writing a program either from a formal specification or from informal requirements.
Correctness-by-construction is a formal technique by means of which a formal specification is mathematically transformed into a program thus ensuring its correctness.
On the contrary, in a post-hoc verification a specification and a program are created, and later it is formally verified that the program satisfies the specification.
Runge et al. \cite{DBLP:conf/fm/RungeTCSW19} conduct a controlled experiment where participants are asked to develop a program by following these two methodologies.

Other works encompassing empirical studies involving FM but that are, at best, loosely related to the present work, are the following.
Some works run experiments to assess, for instance, the comprehensibility of formal specifications w.r.t. natural language speciﬁcations, modularity, or other notations. 
\cite{DBLP:series/amast/DiaconescuF98,%
DBLP:journals/iee/KimFF99,%
DBLP:conf/ease/RazaliSPGW07,%
DBLP:conf/icse-formalise/MansoorBKS23}.
Briand et al. \cite{DBLP:journals/tse/BriandLPY05} run two controlled experiments to find out the impact of OCL in UML analysis.
Rodrigues et al. empirically evaluate whether or not the inclusion of Z specifications helps in the requirement gathering phase of agile development.
Kamsties et al. \cite{DBLP:journals/infsof/KamstiesKR03} run a controlled experiment to measure how easily customers can understand a requirements document depending on whether the document describes the external behavior of the system or it describes how the internal components behave.
Aceituna et al. \cite{DBLP:journals/infsof/AceitunaWDL14} conduct two controlled experiments evaluating whether a traditional fault checklist or a formal technique based on State Transition Diagrams help engineers to find missing functionality and ambiguous statements in informal requirements documents.
Condori{-}Fern{\'{a}}ndez et al. \cite{DBLP:conf/esem/Condori-FernandezDSWTP09} presents an empirical mapping study designed to identify what aspects of software requirement specifications are empirically evaluated.
Paulweber et al. \cite{DBLP:journals/jss/PaulweberSZ21} use a controlled experiment to measure the effectiveness and efficiency of different translation methods from informal requirements into Abstract State Machine \cite{DBLP:books/sp/BorgerS2003} specifications.

\subsection{Background on Formal Specification}
FM can be used in nearly every activity and phase of the software life cycle.
In any case the cornerstone of any FM is the formal statement of some aspect (behavior, property, function, etc.) of the system under consideration.
As an example, consider the informal requirement: \emph{program P shall return the minimum of a set of numbers received as input}. 
This requirement can be formalized using predicate logic and set theory as follows:
\begin{equation}\label{e:ex}
P(S,m) \iff m \in S  \land (\forall x \in S: m \leq x)
\end{equation}
where $S$ is the input set and $m$ its minimum.
From this formula one can deduce that $P(\emptyset,m)$ is false for any $m$ as $m \in \emptyset$ is always false.
This means that the implementation of $P$ should return an exception if it is called with the empty set.
This behavior is harder to deduce from the informal requirement.

Once a formal specification such as \eqref{e:ex} is given, a number of other formal analyses can be performed such as: properties of the specification can be mechanically, some times automatically, proved \cite{DBLP:journals/cacm/BrookerD25,%
DBLP:journals/tocs/KleinAEMSKH14,%
DBLP:conf/fm/BarrettTBNPRZ24};
the specification can be used as a prototype
\cite{DBLP:journals/sttt/LeuschelB08,%
DBLP:journals/tplp/CristiaCR25};
test cases can be, some times automatically, generated
\cite{DBLP:journals/csur/HieronsBBCDDGHKKLSVWZ09,%
DBLP:journals/stvr/CristiaAFPM14,%
DBLP:journals/tplp/CristiaCR25};
the specification can be formally refined into an executable program
\cite{DBLP:journals/sttt/AbrialBHHMV10}.

In this experiment FM are used only to formalize the functionality of a system and implement it from the specification.
Developers read the specification and write the implementation without necessarily using any formal technique.

\paragraph{Structure of the Paper.}
Following the structure proposed by Briand et al. \cite{DBLP:journals/tse/BriandLPY05}, this paper is organized as follows.
The design of the experiment is described in Section \ref{experiment}.
The results of the experiment are presented in Section \ref{results}.
In turn the validity of the experiment is discussed in Section \ref{threat}.
In Section \ref{disc} we analyze and discuss the implications of the results of the experiment and present our conclusions.

\section{\label{experiment}Planning of the Experiment}
This is a controlled experiment where software developers implement a small program corresponding to high-level operations of an ATM software.
The experimental group implements the program from a formal specification whereas the Control group does it from natural language requirements.

Therefore, this experiment has one binary independent variable denoted $Description$, for `functional description from which a program is implemented', taking values in the set $\{FS,IR\}$, for `formal specification' and `informal requirements', respectively.
Besides, the experiment has three dependent variables, namely, quality of the source code, functional correctness of a program and effort.
The goal of this experiment is to determine the effect of $Description$ on quality, correctness and effort.


To support reproducibility, the complete replication package---encompassing all formal and informal requirements documents, datasets, code, and test cases---is permanently archived and publicly available at \url{https://doi.org/10.5281/zenodo.24697238}.




\subsection{Context Selection}
The context of the experiment is the software industry of Rosario (Argentina).
Participants in the experiment are software developers working for small and medium businesses (SMB) of this industrial sector.
As is usual in Rosario, many developers may still be university students.
This sector is composed of a number of SMBs providing software solutions for a range of application domains for domestic and foreign customers, such as: banking, insurance, web and mobile applications, online gambling, robotics, and agricultural industry \cite{PTR_Observatorio_2025,PTR_Directorio_Empresas}.

In Rosario, only Universidad Nacional de Rosario provides a course emphasizing formal specifications\footnote{This course is taught at the fourth year of a master degree in Computer Science (known as \emph{Licenciatura en Ciencias de la Computaci\'on}) since 1998 by the first author.} (e.g. the Z specification language and TLA+ \cite{DBLP:books/aw/Lamport2002}); other universities in the region basically do not mention them.
Furthermore, the course is only about formal specification; students are never asked to implement these specifications, as they are in this experiment.
We are not aware of local software engineers using FM in their professional activities.
Hence, participants will not have any working experience on using FM beyond the exercises on formal specification they might have solved while at university.

The selected programming problem (ATM software) and the chosen implementation technology are representative of the kind of software developed by the local industry---a trend consistent across Argentina, where the financial services sector leads software development (\cite[p. 14]{cessi_opssi_2026_1q}).

Furthermore, the complexity of the programming problem was chosen to avoid both a trivial program and a too complex one.
By defining a too complex program we would risk many participants to quit the experiment halfway through thus putting at risk the experiment itself.

$FS$ and $IR$ are intended to describe the same system.
That is, both groups would have the same $Description$ of the system given in two different ways.
However, by the inherent nature of formal methods, it is expected that $FS$ will contain more details, precision, and fewer ambiguities than $IR$.

\subsection{\label{hypo}Hypotheses}
After informally introducing the research questions and hypotheses in Section \ref{hyp}, here we give a formal definition for source code quality, correctness and \textsf{H1}-\textsf{H3}.

From now on the term `source code quality' will be noted \quale to distinguish it from the more general concept of software quality.
The precise definition of \quale follows the model defined by J{\o}rguensen when he studies agile practices \cite{DBLP:journals/software/Jorgensen19}.
As we have said, the \quale of a particular program is defined as a combination of its cyclomatic and cognitive complexities, and modularity.
Cyclomatic complexity ($\cyc$) is a metric defined by McCabe \cite{DBLP:journals/tse/McCabe76} intended to capture the complexity of a program.
$\cyc$ is a natural number that can be automatically computed by counting the number of linearly independent paths through a program's source code.
We define three intervals for the cyclomatic complexity of a program as indicated in Table \ref{t:scales}.
Then, if $\cyc = G$ for a given program it has low cyclomatic complexity meaning it is considered reasonably simple to understand, test, and maintain---it is a `good' program.

\begin{table}
    \caption{\label{t:scales}Definition of the metrics used to define \quale. $G$, $F$ and $P$ stand for good, fair and poor, respectively.}
\begin{tabularx}{\textwidth}{Xccc}
\toprule
\textsc{Metric} & $G$ & $F$ & $P$
\\\midrule
\textsc{Cyclomatic complexity} & $\cyc \leq 10$ & $10 < \cyc \leq 20$ & $20 < \cyc$
\\
\textsc{Cognitive complexity} & $\cog \leq 10$ & $10 < \cog \leq 20$ & $20 < \cog$
\\
\textsc{Number of files} & $12 < \#f \leq 25$ & $7 < \#f \leq 12$ & $\#f \leq 7$
\\
\textsc{Number of functions} & $25 < \#p \leq 40$ & $15 < \#p \leq 25$ & $\#p \leq 15$
\\
\textsc{Average LOC per file} & $\#l < 30$ & $30 \leq \#l \leq 60$ & $60 < \#l$
\\
\bottomrule
\end{tabularx}
\end{table}

Cognitive complexity ($\cog$) is a metric intended to capture how difficult to comprehend a source code fragment is \cite{DBLP:conf/icse/Campbell18}.
$\cog$ is a natural number computed, for instance, by \textsc{SonarQube}, one of the most popular open-source static analyzer and source code quality control tools
\footnote{\href{https://www.sonarsource.com/}{https://www.sonarsource.com/}}.
As with cyclomatic complexity, programs are classified in three intervals according to their $\cog$ as indicated in Table \ref{t:scales}.
The higher is $\cog$, the harder to comprehend the program.

We define modularity of a program as the combination between the number of files used to store its source code, the number of functions\footnote{Here, function is used generically to denote methods, procedures, or subroutines, depending on the specific programming language.} used to structure the code and the average number of lines of code (LOC) per file.
Clearly, if a program has 100K LOC then having all the code in, say, 5 files looks bad but if the program has 1K LOC it looks much better.
Hence, in order to capture the notion of good and bad modularity it is better and easier to do it for the programs that implement the same given specification.
Once the specification is given, one can envision a collection of the best implementations in terms of modularity and compare any other solution w.r.t. this collection.
Therefore, we develop a reference solution in terms of modularity and use it to define the scales shown in Table \ref{t:scales} for the three metrics composing modularity.
This reference solution (available in the replication package) has 21 files, 31 functions and a total of 587 LOC, which yields an average of 28 LOC per file.
This figure is coherent with the definition of a good (G) the metric average LOC per file -- i.e. \#l $<$ 30 (see Table \ref{t:scales}).
The best solutions are those scoring $G$ for all the three metrics.

Now, modularity of a program (noted $\modu$) is defined as follows.
\begin{equation}\label{eq:modu}
\modu =
\begin{cases}
G & \text{if $\#f = \#p = \#l = G$} \\
P & \text{if $P \in \{\#f, \#p, \#l\}$} \\
F & \text{otherwise}
\end{cases}
\end{equation}
where $f$, $p$ and $l$ stand for files, functions and average LOC per file, respectively.

Finally, the \quale of a program is defined as follows.
\begin{equation}\label{eq:qual}
\quale =
\begin{cases}
G & \text{if $\cyc = \cog = \modu = G$} \\
P & \text{if at least two in $\{\cyc,\cog,\modu\}$ equal $P$} \\
F & \text{otherwise}
\end{cases}
\end{equation}

From now on the term `functional correctness' will be noted \corre to distinguish it from the more general concept of program correctness.
In this experiment \corre of a program is defined in terms of the number of test cases the program passes.
More precisely, let $T$ be a set of test cases to test program $P$.
We say that $P$ passes $t \in T$ if $P(t)$ is the expected result according to $P$'s specification---i.e. $P$ is correct on $t$.
Hence, the \corre of $P$ w.r.t. $T$ is defined as a number in the interval $[0,1]$, as follows.
\begin{equation}
\corre = \frac{\card{\{t \in T \mid \text{$P$ passes $t$}\}}}{\card{T}}
\end{equation}

The third dependent variable, noted \effe, is `the effort needed by a participant to implement the solution'.
\effe includes all the activities carried out to implement the solution such as: reading documents, setting up the development environment, coding, testing, etc.
After implementing the reference solution mentioned above, our effort estimation was between two and four hours.

Now we formulate the experimental hypotheses in Table \ref{t:hyp}, where $\qual$, $\corr$ and $\eff$ stand for the average \quale, \corre and \effe of a sample of programs, respectively.
Precisely, the samples used in this experiment are the programs developed with $Description = FS$ and $Description = IR$.
Notice that we establish 1 person-hour as the limit for a significant difference.

\begin{table}
\caption{\label{t:hyp}Experiment hypotheses. $\qual$, $\corr$ and $\eff$ stand for average \quale, \corre and \effe. \effe is measured in person-hour.}
\begin{center}
\begin{tabularx}{.7\textwidth}{lXcc}
\toprule
 & & \multicolumn{2}{c}{\textsc{Hypothesis}}
\\
& \textsc{Variable} & \multicolumn{1}{c}{\textsc{Null} ($H_0$)} & \multicolumn{1}{c}{\textsc{Alternative} ($H_a$)}
\\\midrule
\textsf{H1} & \quale & $\qual_{FS} \leq \qual_{IR}$ & $\qual_{IR} < \qual_{FS}$
\\
\textsf{H2} & \corre & $\corr_{FS} \leq \corr_{IR}$ & $\corr_{IR} < \corr_{FS}$
\\
\textsf{H3} & \effe & $1 \leq \lvert \eff_{IR} - \eff_{FS} \rvert$ & $\lvert \eff_{IR} - \eff_{FS} \rvert < 1$
\\
\bottomrule
\end{tabularx}
\end{center}
\end{table}

\subsection{Ethical Considerations}
Participation in the experiment is strictly voluntary, uncompensated, confidential, and pseudonymized.
Any personal information is permanently deleted following data collection and organization, leaving the final dataset fully anonymized.  
Candidates receive an invitation (sent by email) to participate that outlines the experiment's scope, the confidentiality commitments described above, and their right to withdraw unconditionally at any point.
Participants provide their informed consent electronically by selecting a required agreement checkbox on the initial survey form after reviewing the study terms in the invitation email.
The invitation email and the initial survey are available in the replication package.

\subsection{\label{selection}Participants}

This section details the recruitment, screening, and group assignment of the practitioners involved in the experiment.

\subsubsection{Recruitment}

Participants in this experiment are software developers of Rosario's software industry.
The invitation to participate in the experiment was sent to Computer Science alumni and students from Universidad Nacional de Rosario; Systems Engineering alumni and students from Universidad Tecnológica Nacional at Rosario; and software developers working at two local SMB.
More than 60 people received the invitation.
In order to establish certain guidelines and determine suitability for participating in the experiment, all interested developers must complete an online survey (available in the replication package) asking information such as the number of years of work experience, knowledge of FM and a list of programming languages they feel comfortable with. 

More than 40 people completed the participation survey (available in the replication package) who were later contacted by email giving them a brief description of the experiment, and to confirm their participation; 6 declined to commit.

\subsubsection{Selection}

Out of the 34 participants who committed to participate in the experiment, 30 were randomly selected to meet the following conditions:

\begin{enumerate}[label=\textit{(\alph*)}]
\item Participants must have at least one year of work experience as software developers;
\item They must be familiar with at least one of the following programming languages: C\#, Python or JavaScript;


\end{enumerate}

The first requirement leaves out developers with purely educational experience. The second requirement is due to the fact that the experiment solution can only be developed using one of those three programming languages. 


\subsubsection{Groups}
The selected 30 participants are divided into three groups: pilot test group, Control group, and FM (or experimental) group.
The pilot test group is composed of 2 developers, representing the Control and FM groups; the Control and FM groups are composed of 14 developers each.
The Control group consists of developers who carry out the experiment under the current working conditions.
That is, they develop the implementation from a natural language description of the system ($IR$).
Those in the FM group develop the solution based on a formal specification of the system ($FS$).

In order to reduce the possible impact of confounding factors on the experiment (analyzed in Section \ref{confound}), these groups are randomly assembled.
The only condition is that the Control and FM groups must be balanced in terms of the number of developers with and without knowledge of FM.
This information is determined from the answers given by participants in the participation survey.


Table \ref{t:prof} summarizes the characteristics of the participants who take part in the experiment.

\begin{table}
\caption{\label{t:prof}Profile of participants (C = Control, F = FM)}
\begin{tabularx}{\textwidth}{Xcccccccc}
\toprule
&
\multicolumn{2}{c}{1-3 y} &
\multicolumn{2}{c}{4-5 y} &
\multicolumn{2}{c}{6-7 y} &
\multicolumn{2}{c}{8+ y}
\\
\textsc{Work experience} & C:8 & F:10 & C:3 & F:2 & C:2 & F:0 & C:1 & F:2
\\\midrule
& &
\multicolumn{2}{c}{20-30 y} &
\multicolumn{2}{c}{31-40 y} &
\multicolumn{2}{c}{41+ y}
&
\\
\textsc{Age range} & & C:13 & F:11 & C:0 & F:2 & C:1 & F:1 &
\\\midrule
&
\multicolumn{4}{c}{\textsc{Yes}} &
\multicolumn{4}{c}{\textsc{No}} 
\\
\textsc{Academic background} &
\multicolumn{2}{c}{C:11} & \multicolumn{2}{c}{F:11} &
\multicolumn{2}{c}{C:2} & \multicolumn{2}{c}{F:2}
\\\midrule
&
\multicolumn{4}{c}{\textsc{Yes}} &
\multicolumn{4}{c}{\textsc{No}} 
\\
\textsc{FM knowledge} &
\multicolumn{2}{c}{C:11} & \multicolumn{2}{c}{F:12} &
\multicolumn{2}{c}{C:3} & \multicolumn{2}{c}{F:2}
\\\midrule
&
\multicolumn{4}{c}{\textsc{Masc}} &
\multicolumn{4}{c}{\textsc{Fem}} 
\\
\textsc{Gender} &
\multicolumn{2}{c}{C:14} & \multicolumn{2}{c}{F:13} &
\multicolumn{2}{c}{C:0} & \multicolumn{2}{c}{F:1} 
\\
\bottomrule
\end{tabularx}
\end{table}

As can be seen, most of them have between one and three years of working experience as software developers.
This is directly related to the age range of the sample. 
It can be concluded that the Control and FM are balanced with respect to these two variables.

The Control and FM groups are balanced with respect to academic background.
The vast majority of them have completed at least three years of a college degree in informatics or some related field. However, it is important to note that Rosario's software sector includes a significant proportion of self-taught programmers who are not represented in this sample.

Both groups are also balanced with respect to the knowledge on FM. Most of the participants have indicated having knowledge on the topic (25 out of 30). Those participants who indicated no having knowledge on FM were evenly distributed between Control (3) and FM (2).

Besides, since all the participants declaring knowledge on FM got that knowledge from the course given by the first author, we can establish\footnote{By checking on the first author's class records.} that only one participant took the course the same year the experiment is conducted.
All the other participants took the course at least two years before with most of them having taken it three years before participating in this experiment.
This is worth mentioning because it shows that their last `experience' with FM is rather limited and old.

Finally, the data reveals a considerable gender imbalance among the participants, which, in any case, is representative of Rosario's software industry.

Overall, the groups are considered to be balanced across most of the participant-related variables examined in the study.

\subsection{\label{task}Activities}

Every participant must carry out the following three tasks.

\begin{enumerate}
\item Choose one of C\#, Python or JavaScript programming languages and solve the assignment as you would normally do at work.
\item Keep track of the hours spent working on the assignment.
\item Indicate in a closing online survey the total number of hours invested in solving the assignment.

\end{enumerate}

Participants carry out the assigned task remotely, autonomously and without supervision.
They have at most one week from the moment they receive the assignment to complete the tasks.
This choice, on one hand, attempts to recreate prevalent working conditions after the COVID-19 lock-down and, on the other hand, it allows us to gather more participants in contrast to summon them on one specific time of a day and place.

As developers may use IA assistants in their daily work, their use is not forbidden in this experiment.
However, participants were asked to solve the assignment without help from other programmers.

\subsection{\label{assignment}Assignment}
The assignment consists in implementing 6 high level operations of an ATM software---see Table \ref{t:tc}. 

There are two different versions of the document describing the assignment: $FS$ and $IR$. Each participant either receive $FS$ or $IR$, never both.

The $IR$ of the assignment is given in a 3 pages long requirements document (available in the replication package) containing detailed descriptions of the following:
\begin{itemize}
\item Submission format and deadline
\item Implementation restrictions and coding template (see Section \ref{instru})
\item General functional description of the program to be implemented
\item Functional description of each operation to be implemented
\end{itemize}
The functional descriptions of two operations are shown in Figure \ref{f:ir}.

\begin{figure}
\begin{tabularx}{\textwidth}{X}
\toprule
\textsc{Withdraw money}: Withdraw the specified amount from the authenticated user's account.
The user may only perform three withdrawals per day, and the amount of each withdrawal must not exceed half of their salary.
It must be taken into account that the ATM has sufficient funds to dispense to the user.
\\\midrule
\textsc{Change password}: Assign the new password to the authenticated user.
The password can be changed only if the new password contains at least 8 characters and is a combination of letters and numbers.
Users may only change their password once per month.
\\\bottomrule
\end{tabularx}
\caption{\label{f:ir}Informal description of two operations given in $IR$}
\end{figure}

In turn, $FS$ is given in a 10 pages long specification document (available in the replication package) containing the first three sections of $IR$ plus a formal statement of each operation of the system.
Figure \ref{f:fs} shows part of the formal specification of \textsc{Withdraw money}.
The specification language is inspired in the B \cite{Abrial00} and Z notations.
We decided not to use any of those notations to avoid their syntactic burden---which comes handy when dealing with large specifications.
However, predicate logic, set theory and state machines are widely taught concepts that developers who have attended at least 3 years of a college level degree would not find alien.
Therefore, the specification takes the form of a state machine whose state space is given by some typed state variables (e.g. $atmbal$) accessible to operations.
Operations may also depend on input (e.g. $id?$) and produce output parameters (e.g. $res!$).
Complex operations are given as the disjunction of predicates that specify the normal (e.g. $WithdrawOK$) and erroneous (e.g. $WrongUser$) behaviors.
Then, any of these predicates is specified in terms of pre-conditions (e.g. $id? \in \dom users$) and post-conditions given as assignments (e.g. $atmbal := atmbal - am?$) to state variables or output parameters.
Participants have at their disposal a detailed manual of the formal notation (available in the replication package).
They are encouraged but are not forced to read it before starting with the implementation.

\begin{figure}
\textsc{State Variables:} $balances \in ID \pfun \nat; atmbal \in \nat; users \in ID \pfun NAME; \dots$
\[
Withdraw(id?:ID,pass?:PASS,am?:AMT,res!:RES) \defs \\
\tac WithdrawOK (id?,pass?,am?,res!) \\
\tac \lor WrongUser(id?,res!) 
\lor \dots \lor NoMoneyATM(am?,res!)
\also
WithdrawOK (id?,pass?,am?,res!) \defs \\
\tac id? \in \dom users \land passwords(id?) = pass? \land \dots \\
\tac \land atmbal := atmbal - am? \land  balances := balances \oplus (id?, balances(id?) - am?)
\]
\caption{\label{f:fs}Snippet of the formal specification of \textsc{Withdraw money}}
\end{figure}

\subsection{\label{confound}Confounding Variables}
Some factors beyond the presence of a formal specification may affect the \quale or \corre of an implementation.
We have identified the following potential confounding variables some of which are intrinsic to working with subjects.


\begin{enumerate}[label=CV\arabic*,leftmargin=1cm]
\item\label{max} Maximum time used to complete the task: the task is expected to be solved in 2 to 4 hours.
Having 1 week could help them in delivering better solutions compared to normal working conditions.
\item\label{fat} Participant fatigue or stress: participants will likely engage in the experiment after work meaning they might be fatigued or stressed.
\item\label{fm} Knowledge of FM: some participants have prior knowledge of FM, which could help them develop the experiment solution.
\item\label{pl} Proficiency in C\#, Python or JavaScript: some participants may not fully master any of them.
\item\label{haw} Hawthorne effect: participants may behave differently when they know they are being studied or that their performance will be evaluated.
\item\label{nov} Novelty effect: some participants may be more motivated than others when learning or implementing a new technique.
\end{enumerate}

Randomly assigning developers to the Control and FM groups is the standard procedure to mitigate the potential values of the confounding factors \ref{max}, \ref{fat}, \ref{haw} and \ref{nov}, analyzed in Section \ref{confound}.

To mitigate \ref{fm}, half of the developers with knowledge of FM are randomly assigned to the Control group and the other half to the FM group.

Control of \ref{pl} is achieved by letting participants to choose a programming language among C\#, Python and JavaScript.
These languages are not only among the three most widely used in the software industry worldwide, and in Rosario's in particular, but they were also selected by most participants in the participation survey.

The ability of participants to perform the assigned task remotely, autonomously and without supervision contributes to reduce the impact of \ref{fat}, as they can engage in the experiment at a time when they feel most comfortable and attentive.

\subsection{\label{instru}Instrumentation}
Participants are allowed to use any type of tool to develop the solution of the assignment.
They may use their preferred text editor or IDE but we encourage them to use Replit\footnote{\href{https://replit.com}{https://replit.com}}, an online IDE.
Replit supports the three chosen programming languages and saves developers from installing external components they may need to implement the solution.
Moreover, we provide a brief user manual (available in the replication package) to help them with the first steps into using Replit.
In a word, letting participants to choose development tools and letting them know about Replit, helps to reduce the burden of participating in the experiment thus further contributing to controlling \ref{fat} and \ref{pl} (see Section \ref{confound}).

As described in Section \ref{assignment}, both $FS$ and $IR$ include a section on implementation restrictions. To facilitate compliance with these restrictions, we provide coding templates (available in the replication package).
These constraints are established to simplify the computation of \corre for each solution. Because \corre is defined by the number of tests passed, executing the \emph{same} test suite across all solutions is necessary. 
This implies that the test set should be computed by considering just the functionality described by the formal specification.
See Section \ref{measure-corr} for more information about how the test set was produced using $FS$. 
In other words, test cases should not depend on the particular coding of each solution.
On the other hand, if the interface defined by some participant for their solution is quite different from the interface defined by another developer, then testing these two solutions would be considerably difficult---not to mention testing 28 of them.
Hence, we impose the following implementation restrictions.
\begin{enumerate}
\item The entry point to the system shall be implemented as a command-line program.
For instance, a solution implemented in Python shall be called as follows:
\[
\text{\Verb+python main.py +} \langle operation \rangle\ a_1, a_2, \dots
\]
where $\langle operation \rangle$ is an identifier given in \textsc{Implemented as} of Table \ref{t:tc} and $a_1, a_2, \dots$ represent the arguments of that operation.
\item The state of the system shall be implemented by the \verb+State+ class provided as part of the template (available in the replication package).
This class implements functionality to save and retrieve the state of the system in a JSON format.
\item An implementation template for the entry point of the system providing a switch statement to select any of the available operations.
\end{enumerate}
Figure \ref{f:code} shows snippets of the implementation template for Python.
In this way all the solutions will comply to a basic uniform interface without imposing severe design decisions.
Participants should complete the template by implementing the lines marked as \Verb+TODO+.

\begin{SaveVerbatim}{state}
class State:
  def save(self):
    json = {}
    # TODO: complete here
    with open("state.json","w") as sfile:
        dump(json, sfile)
  def retrieve():
    content = ""
    if exists("state.json"):
        with open("state.json","r") as sfile:
            content = sfile.read()
    if content != "":
        json = loads(content)
        state = State()
        # TODO: complete here
        return state
    else:
        return State.__initial()
  def __initial():
    state = State()
    # TODO: complete here
    return state
\end{SaveVerbatim}

\begin{SaveVerbatim}{main}
def main(args: list):
  if len(args) == 0:
    print("no arguments")
    exit(1)

  if args[0] == "withdraw":
    # TODO: complete here
    pass

  elif args[0] == "chpass":
    # TODO: complete here
    pass

  elif args[0] == "balance":
      # TODO: complete here
      pass
      
  ........................

  else:
    print("invalid op.")
    exit(1)
\end{SaveVerbatim}

\begin{figure}
\subfloat[State class\label{f:state}]{%
\begin{minipage}{.55\linewidth}
\UseVerbatim{state}
\end{minipage}
}
\quad{\vrule width .1pt}\quad
\subfloat[Main file\label{f:main}]{
\begin{minipage}{.45\linewidth}
\UseVerbatim{main}
\end{minipage}
}
\caption[fragile]{\label{f:code}Code template for Phyton. Developers should complete \Verb+TODO+.}
\end{figure}

\subsection{Measuring Dependent Variables}
In this section we provide technical details on how we measure \quale and \corre for each solution.
Recall that \effe is measured simply from the figures reported by participants in the closing survey (Section \ref{task}).

\subsubsection{Measuring Quality}
As explained in Section \ref{hypo}, \quale of a solution is computed from its cyclomatic and cognitive complexities and its modularity, which in turn is computed from its number of files, functions and LOC.
All these metrics are collected using \textsc{SonarQube Cloud}.%
\footnote{\href{https://www.sonarsource.com/products/sonarqube/cloud/}{https://www.sonarsource.com/products/sonarqube/cloud/}}
This is a cloud-based code analysis service built on \textsc{SonarQube}.
The cognitive and cyclomatic complexities, and number of LOC are averaged according to the number of files in the solution.


\subsubsection{\label{measure-corr}Measuring Correctness}
The \corre of a solution is measured w.r.t. a test case set, as described in Section \ref{hypo}.
These test cases are generated from $FS$ by a tool implementing a model-based testing method known as the Test Template Framework (TTF) \cite{DBLP:journals/stvr/CristiaAFPM14}.
The TTF provides some testing tactics to systematically generate unit test cases for each operation of a state machine described in terms of predicate logic and set theory.
In this way the test set generated by applying the TTF is independent of every solution and determines the correctness of any solution w.r.t. to the formal specification.
The application of the TTF to the ATM software specification generates a total of 35 test cases (available in the replication package) distributed among the 6 operations as shown in Table \ref{t:tc}.
Each test case establishes values for the initial state, the input parameters of the corresponding operation and the expected output, including the final state.

In order to avoid possible bias, the test set used to measure \corre is not made available to participants.

\begin{table}
\caption{\label{t:tc}Test cases for each operation of the system}
\begin{center}
\begin{tabularx}{.75\textwidth}{Xlc}
\toprule
\textsc{Operation} & \textsc{Implemented as} & \textsc{Test cases}
\\\midrule
\textsc{Withdraw money} & \verb+withdraw+ & 9
\\
\textsc{Change password} & \verb+chpass+ & 6
\\
\textsc{Query balance} & \verb+balance+ & 3
\\
\textsc{Add user} & \verb+add+ & 5
\\
\textsc{Load cash} & \verb+cash+ & 4
\\
\textsc{Query transactions} & \verb+transactions+ & 8
\\
\bottomrule
\end{tabularx}
\end{center}
\end{table}

Although the coding templates discussed in Section \ref{instru} provide a basic uniform interface across all solutions, they may still have many differences.
For instance, even though all solutions will store and retrieve the state of the system in JSON format in file \verb+state.json+ (Figure \ref{f:state}), each solution may save a different data structure in that file.
On the other hand, the initial and final states of each test case are given in a certain data structure, which can be different from those chosen by the participants.
Hence, in order to execute test cases on the solution of each participant we must first adapt our data structures to theirs.
Same considerations apply to other inputs and outputs making part of the interface of operations.

For that reason, we develop a simple Python test adapter (available in the replication package) whose main function is to translate our test cases to each solution by mapping the data structures used by participants back and forth between those used by our test cases.
The adapter defines an abstract class implemented by a concrete class for each solution.

These adapters are part of a larger Python testing execution engine developed for the experiment (available in the replication package).
The testing engine executes the test set on each solution and determines whether the solution has passed each test case.
Given a solution $P$ and a test case $t = (t_i,t_o)$, where $t_i$ are the input values and $t_o$ are the expected output values, the testing engine:
\begin{enumerate}
\item Calls in the adapter of $P$ to transform $t_i$ into $t'_i$.
\item Executes $P$ on $t'_i$ producing some output $o$ and an exit value.
\item If exit value is good, next step is executed; otherwise $P$ does not pass $t$.
\item Calls in the adapter again to transform $o$ into $o'$.
\item Compares $o'$ with $t_o$ to determine whether $P$ passes $t$ or not.
\end{enumerate}
Checking the exit value may include catching exceptions thrown by $P$ or by the underlying execution system (e.g. Python's runtime). The testing engine can be configured to distinguish both kinds of exceptions to effectively determine the outcome of each test.

\subsection{\label{pilot}Pilot test}

We did a pilot test of the experiment. This pilot test was performed by two developers of the initial screening set. One of them performed the activities meant to be completed by the Control group, whereas the other one those corresponding to the FM group's. These two participants did not participant in the actual experiment.
We believe that running this pilot test was crucial for the success of the full experiment.
Specifically, we reduced from 8 to 6 the operations to implement due to the excessive time it required; the coding template mentioned in Section \ref{task} was implemented with emphasis in saving and retrieving the state of the system because both participants mentioned investing a few hours on this when, at the same time, this part of the solution has little to do with the described functionality (see Section \ref{instru} for more details); and the user's manual of the formal notation was improved.

\section{\label{results}Results}
In this section we report the empirical findings of the experiment.
We first present the quantitative and statistical analyses structured around our three research questions (\textsf{RQ1}--\textsf{RQ3}), followed by qualitative observations derived from inspecting the submitted implementations.
Datasets and R analysis scripts are available in the replication package.

To evaluate hypotheses \textsf{H1}--\textsf{H3} (Table~\ref{t:hyp}), we apply the non-parametric Mann--Whitney $U$ test at a significance level of $\alpha = 0.05$, accompanied by the rank-biserial correlation ($r$) as a measure of effect size. Additionally, we compute Spearman's rank correlation coefficient ($r_s$) to assess relationships between \effe and \quale
 and \corre.

\subsection{\label{quale}RQ1: Program Quality}
\begin{figure}[htbp]
  \centering
  \begin{subfigure}[b]{\textwidth}
    \centering
    \includegraphics[width=\textwidth]{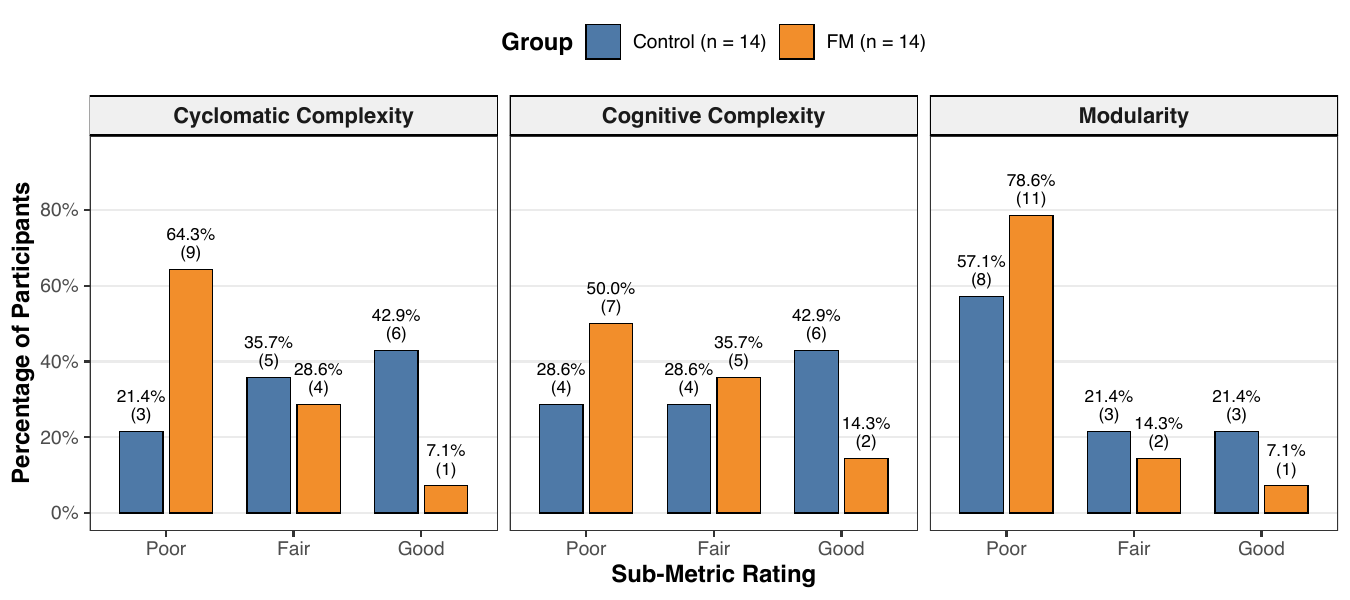}
    \caption{The three sub-metrics composing \quale}
    \label{f:3}
  \end{subfigure}
  
  \vspace{1em}

  \begin{subfigure}[b]{0.6\textwidth}
    \centering
    \includegraphics[width=\textwidth]{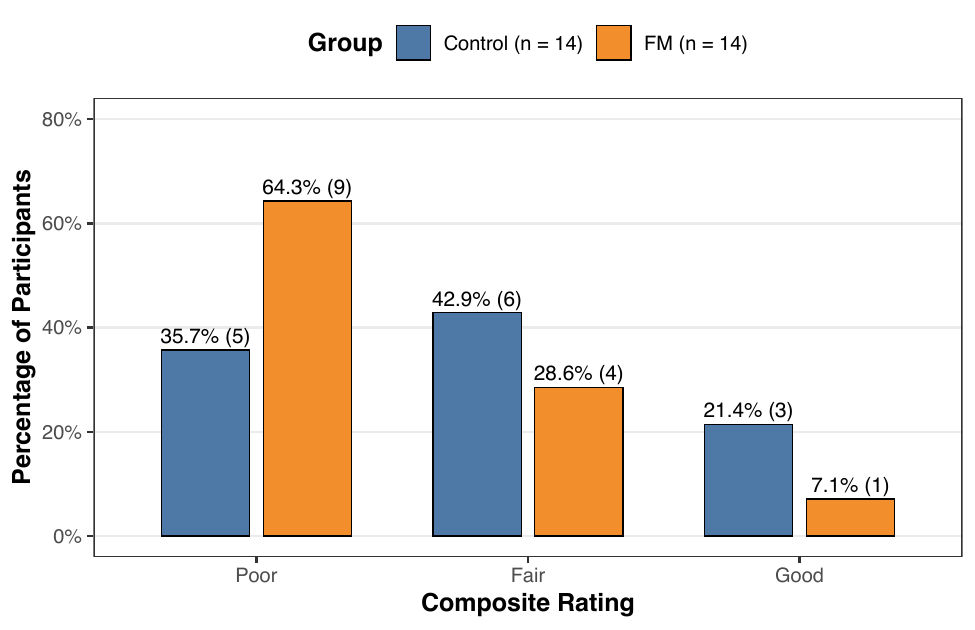}
    \caption{Composite \quale}
    \label{f:qual}
  \end{subfigure}

  \vspace{1em}

  \begin{subfigure}[b]{0.8\textwidth}
    \centering
    \includegraphics[width=\textwidth]{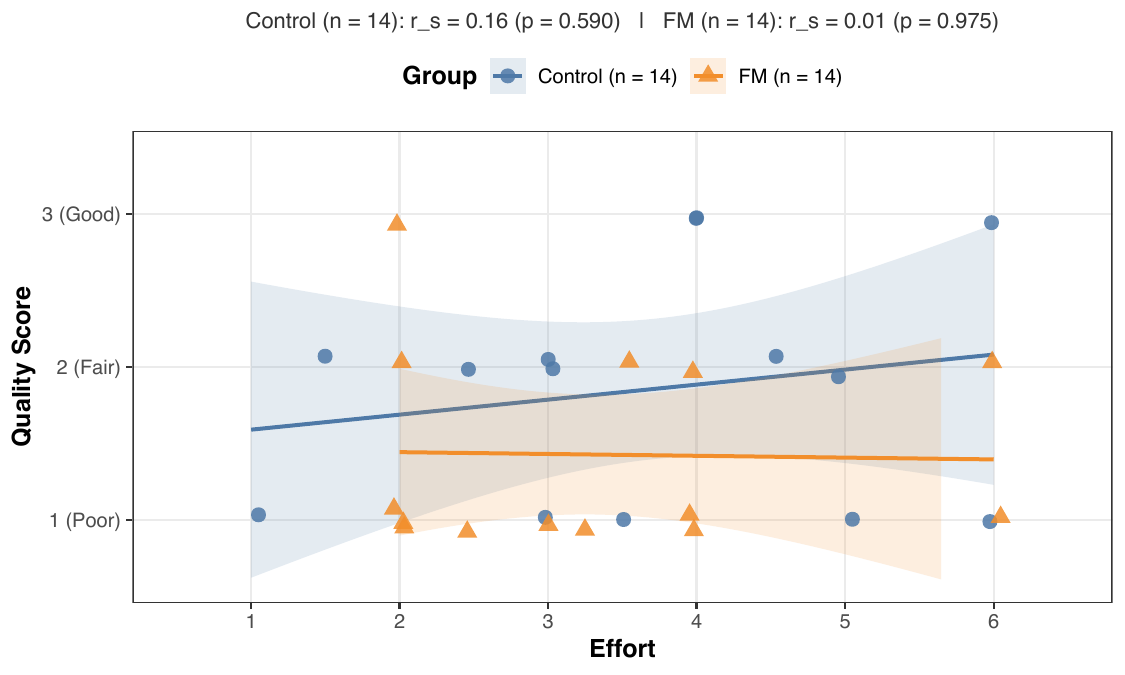}
    \caption{\effe versus \quale}
    \label{f:qual-effort-corr}
  \end{subfigure}

  \caption{Overview of quality sub-metrics, composite assessment, and effort relationship.}
  \label{f:overall_quality}
\end{figure}

Figure~\ref{f:overall_quality} summarizes the results obtained by both groups for cyclomatic complexity, cognitive complexity, and modularity, which are combined into the composite \quale metric as defined in Section~\ref{hypo}.

Regarding cyclomatic complexity (Figure~\ref*{f:overall_quality}\subref{f:3}), the Control group achieved more favorable ratings than the FM group, with 78.6\% (11/14) of participants classified as \emph{Fair} or \emph{Good}---comprising 35.7\% (5/14) \emph{Fair} and 42.9\% (6/14) \emph{Good}---compared to only 35.7\% (5/14) in the FM group---comprising 28.6\% (4/14) \emph{Fair} and 7.1\% (1/14) \emph{Good}.
For cognitive complexity, although the distribution still favored the Control group at 78.6\% (11/14) rated as \emph{Fair} or \emph{Good}, the FM group improved in relation to its cyclomatic complexity scores, reaching 50.0\% (7/14) rated as \emph{Fair} or \emph{Good}---comprising 35.7\% (5/14) \emph{Fair} and 14.3\% (2/14) \emph{Good}.
Modularity---computed from the number of files, functions, and average LOC per file according to~\eqref{eq:modu}---was predominantly low across both cohorts, with 57.1\% (8/14) of solutions in the Control group and 78.6\% (11/14) in the FM group rated as \emph{Poor}.

When aggregating these dimensions into the composite \quale metric via~\eqref{eq:qual} (Figure~\ref*{f:overall_quality}\subref{f:qual}), exactly half of all submitted solutions, 50.0\% (14/28), were rated as \emph{Poor}. 
Overall, the Control group achieved higher quality ratings, with 64.3\% (9/14) of solutions classified as \emph{Fair} or \emph{Good}---42.9\% (6/14) \emph{Fair} and 21.4\% (3/14) \emph{Good}---compared to 35.7\% (5/14) in the FM group---28.6\% (4/14) \emph{Fair} and 7.1\% (1/14) \emph{Good}.
Encoding the ordinal categories numerically ($\text{Poor} = 1$, $\text{Fair} = 2$, $\text{Good} = 3$) yields a mean score of $1.43$ ($\text{Mdn} = 1.00$) for the FM group versus $1.86$ ($\text{Mdn} = 2.00$) for the Control group.
A one-tailed Mann--Whitney $U$ test confirms that \quale scores in the FM group were not significantly higher than those in the Control group ($U = 67$, $p = .944$, $r = 0.27$). Consequently, we cannot reject the null hypothesis for \textsf{H1}. 

Finally, Figure~\ref*{f:overall_quality}\subref{f:qual-effort-corr} and Spearman's rank correlation analysis confirm no statistically significant monotonic relationship between \effe and \quale in either the Control group ($r_s = 0.16$, $p = .590$) or the FM group ($r_s = 0.01$, $p = .975$).

\subsection{RQ2: Program Correctness}
\begin{figure}[htbp]
  \centering
  \begin{subfigure}[b]{\textwidth}
    \centering
    \includegraphics[width=\textwidth]{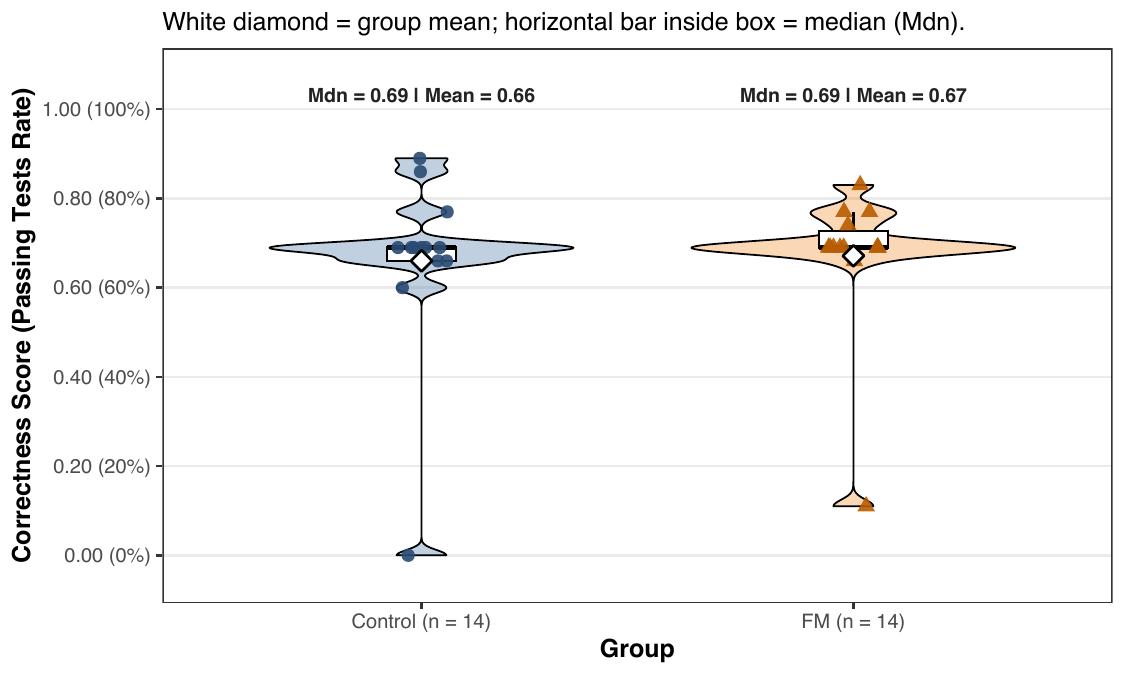}
    \caption{Distribution of \corre}
    \label{f:corr}
  \end{subfigure}
  
  \vspace{1em}

  \begin{subfigure}[b]{\textwidth}
    \centering
    \includegraphics[width=\textwidth]{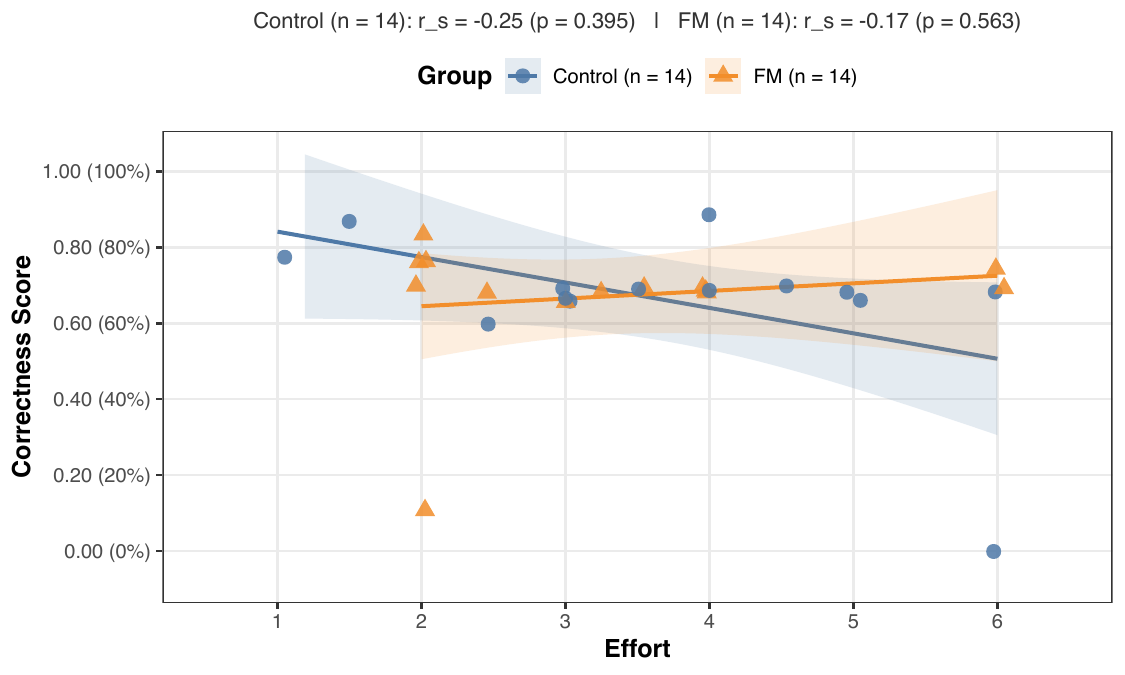}
    \caption{\effe versus \corre}
    \label{f:corrcorr}
  \end{subfigure}

  \caption{Correctness distribution and effort-versus-correctness relationship}
  \label{f:correctness_overall}
\end{figure}

Table~\ref{t:corr_desc} summarizes the descriptive statistics for \corre, and Figure~\ref*{f:correctness_overall}\subref{f:corr} illustrates its distribution across both groups.
While the Control group achieved the highest individual correctness score at 88.6\% (31/35; score $0.89$), its performance exhibited wider dispersion ($\text{SD} = 0.21$, $\text{IQR} = 0.09$).
Conversely, the FM group demonstrated more consistent and homogeneous outcomes ($\text{SD} = 0.17$, $\text{IQR} = 0.07$), with 50.0\% (7/14) of its participants passing 68.6\% (24/35; score $0.69$) of the test cases, causing the median ($\text{Mdn} = 0.69$) to coincide with the first quartile ($Q_1 = 0.69$).
Both groups exhibited a single severe low-performing outlier---0.0\% (0/35; score $0.00$) in Control and 11.4\% (4/35; score $0.11$) in FM---and both achieved an identical median correctness score of $0.69$ (24/35 test cases).

\begin{table}[htbp]
\centering
\caption{Descriptive statistics of \corre scores (proportion of passed test cases out of 35) for the Control ($n=14$) and FM ($n=14$) groups.}
\label{t:corr_desc}
\begin{tabularx}{.83\textwidth}{l c c c c c c c c}
\toprule
\textsc{Group} & $n$ & \textsc{Mean} & \textsc{SD} & \textsc{Mdn} & $Q_1$ & $Q_3$ & \textsc{IQR} & \textsc{Min--Max} \\
\midrule
Control & 14 & 0.66 & 0.21 & 0.69 & 0.66 & 0.75 & 0.09 & 0.00--0.89 \\
FM & 14 & 0.68 & 0.17 & 0.69 & 0.69 & 0.76 & 0.07 & 0.11--0.83 \\
\bottomrule
\end{tabularx}
\end{table}

Table~\ref{t:corr_ops} breaks down \corre across the 35 functional test cases\footnote{An additional preliminary sanity-check test (\texttt{pruebaAdaptador}) was executed prior to functional evaluation to verify command-line interface compliance and is excluded from the 35 functional test cases reported in Table~\ref{t:corr_ops}.} grouped by system operation.

\begin{table}[htbp]
\centering
\caption{Mean test-case pass rates (and average passed tests) by system operation for the Control ($n=14$) and FM ($n=14$) groups.}
\label{t:corr_ops}
\begin{tabularx}{.86\textwidth}{l c c c}
\toprule
\textsc{System Operation} & \textsc{Test Cases} & \textsc{Control Group} & \textsc{FM Group} \\
\midrule
\textsc{Withdraw money} & 9 & 72.22\% (6.50) & \textbf{75.40\% (6.79)} \\
\textsc{Query transactions} & 8 & 43.75\% (3.50) & 43.75\% (3.50) \\
\textsc{Change password} & 6 & 73.81\% (4.43) & \textbf{77.38\% (4.64)} \\
\textsc{Create user} & 5 & \textbf{74.29\% (3.71)} & 71.43\% (3.57) \\
\textsc{Deposit money} & 4 & \textbf{71.43\% (2.86)} & 69.64\% (2.79) \\
\textsc{Check balance} & 3 & 66.67\% (2.00) & \textbf{71.43\% (2.14)} \\
\bottomrule
\end{tabularx}
\end{table}

Notably, the FM group achieved higher mean pass rates than the Control group on \textsc{Withdraw money} at 75.40\% (6.79/9) vs.\ 72.22\% (6.50/9), \textsc{Change password} at 77.38\% (4.64/6) vs.\ 73.81\% (4.43/6), and \textsc{Check balance} at 71.43\% (2.14/3) vs.\ 66.67\% (2.00/3).
Conversely, the Control group outperformed the FM group on \textsc{Create user} at 74.29\% (3.71/5) vs.\ 71.43\% (3.57/5) and \textsc{Deposit money} at 71.43\% (2.86/4) vs.\ 69.64\% (2.79/4), while both cohorts achieved identical performance on \textsc{Query transactions} at 43.75\% (3.50/8).
Across both groups, \textsc{Query transactions} proved to be the most error-prone operation, with mean pass rates below 44.0\%.

A one-tailed Mann--Whitney $U$ test indicates that \corre scores in the FM group ($\text{Mdn} = 0.69$) were not significantly higher than those in the Control group ($\text{Mdn} = 0.69$, $U = 114.5$, $p = .216$, $r = 0.14$). 
Thus, the null hypothesis for \textsf{H2} cannot be rejected. 

Moreover, the scatter plot in Figure~\ref*{f:correctness_overall}\subref{f:corrcorr} and Spearman's rank correlation confirm no statistically significant relationship between development \effe and \corre for either the Control group ($r_s = -0.25$, $p = .395$) or the FM group ($r_s = -0.17$, $p = .563$).

\subsection{RQ3: Development Effort}
\begin{figure}[htbp]
  \centering
  \includegraphics[width=\textwidth]{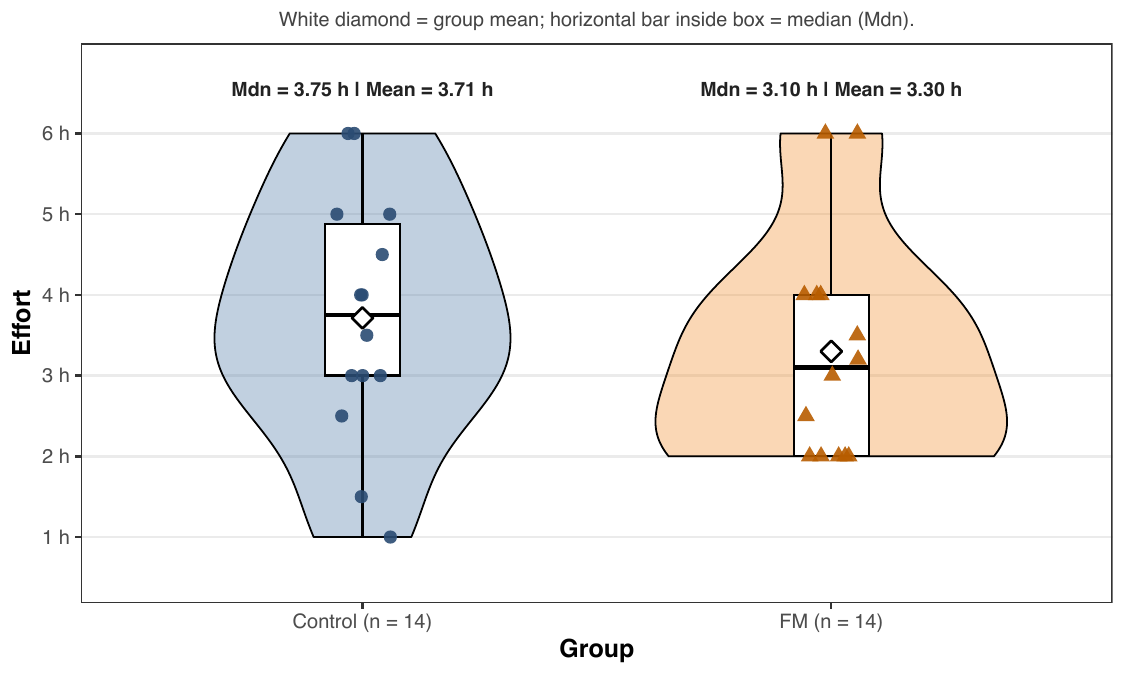}
  \caption{Development effort (person-hours) by group.}
  \label{f:time}
\end{figure}

Development \effe (measured in person-hours) was collected via the closing survey.
As shown in Figure~\ref{f:time}, the FM group required less median effort ($\text{Mdn} = 3.10\text{ h}$; $\text{Mean} = 3.30\text{ h}$) to implement the solution than the Control group ($\text{Mdn} = 3.75\text{ h}$; $\text{Mean} = 3.71\text{ h}$).
Additionally, the Control group exhibited substantially greater variability and dispersion in completion time than the FM group.

Despite the lower median and tighter spread observed in the FM group, a two-tailed Mann--Whitney $U$ test reveals no statistically significant difference in development effort between the FM and Control groups ($U = 79.5$, $p = .404$, $r = 0.16$).
Accordingly, we cannot reject the null hypothesis for \textsf{H3}, indicating that implementing a system solely from formal specifications requires comparable effort to implementing it from informal requirements.

\subsection{Qualitative Observations}
Manual inspection of the 28 submitted solutions revealed three recurring software engineering deficiencies across both cohorts: \begin{enumerate*}[label=\textit{(\alph*)}]
\item poor modularization;
\item suboptimal selection of data structures; and
\item missing validation of input parameters.
\end{enumerate*}

\paragraph{Poor modularization.}
Only 25.0\% (7/28) of participants decomposed system operations into separate modules or files.
The remaining 75.0\% (21/28) grouped all functionality into a single module or implemented the entire solution directly within the main entry file, resulting in monolithic files exceeding 300 LOC.
The FM group exhibited weaker modularization than the Control group.

\paragraph{Literal translation of specification state.}
Several participants in the FM group implemented the system state by directly translating the abstract state variables from the formal specification.
For example, some developers represented the $users$ variable (Figure~\ref{f:fs}) using a simple key-value store, leading to inefficient data structures where more appropriate abstractions could have been selected.
While modeling state via abstract relations and functions is standard practice in B and Z specifications, a literal one-to-one translation does not always yield optimal implementation-level data structures.

\paragraph{Lack of input validation.}
Only 28.6\% (8/28) of participants validated command-line input parameters. 
Executing a supplementary set of test cases with invalid inputs caused several implementations to throw unhandled exceptions, while others terminated silently with erroneous outputs.
For instance, one implementation allowed \textsc{Withdraw money} to be invoked without specifying a withdrawal amount, terminating without error while leaving the system in an inconsistent state containing a null-amount transaction.
Both groups performed equally poorly in this regard.

\section{\label{threat}Threats to Validity}
We now analyze the threats that could put in danger the validity our experiment.

\paragraph{Construct Validity}

The construction of the experiment is considered valid, since the independent variable is correctly defined, easily controllable, and not affected by any uncontrolled external factors.
Along these lines, a relevant decision in the design of this experiment is that the FM group receives only the formal specification in order to develop the assignment solution.
This ensures that the independent variable has only two possible values: the presence or absence of a formal specification.

Measuring \corre by the number of test cases passed by a solution is aligned with how developers understand correctness in their daily work.
On the contrary, measuring it with more formal techniques (e.g. formal proof) would deviate from how industry perceives correctness.
Likewise, \quale is measured by a combination of complexity metrics computed by static analyzers widely used in industry and modularity, a well-established goal in software development.
Hence, also \quale is operationalized by means of standard industry practices.
Finally, the mere fact of measuring \quale as the result of combining three of its aspects contributes to the validity of the construct.

\paragraph{Internal Validity}
For this research, it is considered that, during the early stages of the experimental design, the greatest possible number of external factors and extraneous variables were identified and mitigated.

On the other hand, all possible direct interaction with the participants was also eliminated in order to prevent researcher bias from influencing the results. This can be observed both in the participation survey conducted for the experiment and in the responses provided to the participants during the execution of the experiment.
In particular, we never state the exact purpose of the experiment to prevent participants from guessing the experiment's hypotheses thus acting in accordance with their attitude towards the hypotheses.

\paragraph{External Validity}

In terms of external validity, the experimental tasks correspond directly to activities commonly performed daily in the software industry. Furthermore, the 28 recruited participants represent a substantial cohort for a controlled experiment involving formal techniques. Table~\ref{t:part} contextualizes our sample size against representative controlled experiments in software engineering. In particular, ter Beek and Ferrari~\cite{DBLP:journals/mdpisoftware/BeekF22} recommend a minimum of 12 participants to evaluate the usability of a formal technique; our sample size more than doubles this baseline. The cohort also exhibits considerable diversity regarding professional experience and domain background, mitigating selection bias and supporting the generalizability of our findings.

\begin{table}
\begin{center}
\caption{\label{t:part}Number of participants in some well-known experiments on Software Engineering}
\begin{tabularx}{\textwidth}{lXc}
\toprule
\textsc{Experiment} & \textsc{Description} & \textsc{Participants}
\\\midrule
Goel-Sahoo \cite{DBLP:conf/issre/GoelS91} & Z vs informal requirements & 5
\\
Sobel-Clarkson \cite{DBLP:journals/tse/SobelC02} & First-order logic vs informal requirements & 19
\\
Arisholm et al. \cite{DBLP:journals/ese/ArisholmSJ01} & Changeability OO design & 24
\\
\emph{This experiment} & \emph{Formal spec. vs informal requirements} & \emph{28}
\\
Briand et al. \cite{DBLP:journals/tse/BriandLPY05} & OCL vs UML for model comprehension & 38
\\
J{\o}rgensen-Carelius \cite{DBLP:journals/tse/JorgensenC04} & Software project bidding & 50
\\\bottomrule
\end{tabularx}
\end{center}
\end{table}

\section{\label{disc}Discussion and Conclusions}
As the numbers show, the experiment does not provide enough evidence as to say that formal specifications, by themselves, will produce better software.
However, this is one way to looking at the story.
Another way to looking at it says that developers who at best have written a few simple formal specifications from natural language descriptions, as part of a course on FM, have produced software of comparable quality and correctness, with the same effort, than developers who have been coding from informal requirements, in an industrial setting, for at least one year.
But this other view of the story does not end here.
So, consider this.
\begin{enumerate}
\item The results are consistent with inexperienced developers on FM performing roughly equally well than when they work without FM.
\item However, participants of the FM group made some bad decisions when implementing the specification but, at the same time, they have a null experience in the very task they are asked to carry out.
\item Once a formal specification has been written a number of other activities can be automated; this experiment does not account for them.
For instance, there exist tools to automatically generate test cases from the specification (e.g. \cite[Section 6]{DBLP:journals/tplp/CristiaCR25}); and the specification can be used as a functional prototype to, e.g., validate requirements early on (e.g. \cite[Section 4]{DBLP:journals/tplp/CristiaCR25}).
\item The requirements document used in this experiment is among the best industry usually sees.
Most often developers code from far incomplete, ambiguous and inaccurate requirements.
Then, the slightly better performance of the Control group might come from working with well-documented requirements.
But they cannot go any further because informal requirements cannot be written significantly better.
\item The size and complexity of the assignment (6 high-level ATM software operations) might not have been enough as to make FM to show their (alleged) superiority w.r.t. natural language descriptions.
\end{enumerate}

All these considerations lead us to conclude that the experiment conducted as part of this work speaks in favor of FM.
More experienced developers with FM working on a more challenging assignment would likely perform better and the formal specification will help them to increase their productivity to levels that are unreachable with informal artifacts.

Precisely, the last sentence opens the door to a few new experiments to test the inclusion of a formal specification in the software life cycle.


\section*{Declarations}

\subsection*{Funding}
The authors did not receive support from any organization for the submitted work.

\subsection*{Competing Interests}
The authors have no relevant financial or non-financial interests to disclose.

\subsection*{Data Availability}
The datasets generated and analyzed during the current study, along with the complete replication package (including source code and analysis scripts), are permanently archived at \url{https://doi.org/10.5281/zenodo.24697238}~\cite{replication-package}.

\bibliographystyle{plain}
\bibliography{biblio.bib}

\end{document}